\documentclass[journal ]{new-aiaa}
\usepackage[utf8]{inputenc}
\usepackage{textcomp}

\usepackage{graphicx}
\usepackage{amsmath}
\usepackage[version=4]{mhchem}
\usepackage{siunitx}
\usepackage{longtable,tabularx}
\usepackage{subcaption}
\usepackage{float}
\usepackage{booktabs}
\usepackage{array}
\newcolumntype{C}[1]{>{\centering\arraybackslash}p{#1}}
\title{An Open-source CFD Model of a Turbofan Engine for Next-Generation Aircraft}

\author{Shreyash Gulati \footnote{Visiting Assistant Professor, Mechanical Engineering; Formerly, Assistant Professor, Mechanical Engineering, Penn State Altoona, Altoona, PA 16601 and Postdoctoral Researcher, University of Tennessee, Knoxville, TN 37996; gulatis@lafayette.edu (corresponding author)}}
\affil{Lafayette College, Easton, PA 18042}
\author{Oriana Palumbo \footnote{Graduate Research Assistant; Formerly, Research Assistant, University of Tennessee, Knoxville, TN 37996}}
\affil{University of Tennessee Space Institute, Tullahoma, TN 37388}
\author{Lawton Shoemake \footnote{Postdoctoral Researcher}}
\author{David Palmer \footnote{Graduate Assistant}}
\affil{University of Tennessee, Knoxville, TN 37996}
\author{James Coder \footnote{Associate Professor, Aerospace Engineering; Formerly, Assistant Professor, University of Tennessee, Knoxville, TN 37996}}
\affil{The Penn State University, University Park, PA 16802}

\begin{document}

\maketitle

\section*{Nomenclature}
{\renewcommand\arraystretch{1.0}
\noindent\begin{longtable*}{@{}l @{\quad=\quad} l@{}}
$M$  & Farfield Mach number\\
$T_{\infty}$ & Farfield Temperature\\
$Re_{\infty}$ & Farfield (per unit length) Reynolds number\\
$\dot{m}_0$ & Mass flow rate at the engine entrance\\
$V_0$ & Velocity at the engine entrance\\
$A_{fe}$ & Flow area at the fan entrance\\
$\dot{m}_{fe}$ & Mass flow rate at the fan entrance\\
$P_{fe}$ & Static pressure at the fan entrance\\
$P_{T_{fbn}}$ & Total pressure at the fan bypass nozzle entrance\\
$T_{T_{fbn}}$ & Total temperature at the fan bypass nozzle entrance\\
$\dot{m}_{fbnex}$ & Mass flow rate at the exit of the fan bypass nozzle\\
$V_{fbnex}$ & Velocity at the exit of the fan bypass nozzle\\
$P_{T_{cne}}$ & Total pressure at the core nozzle entrance\\
$T_{T_{cne}}$ & Total temperature at the core nozzle entrance\\
$\dot{m}_{cnex}$ & Mass flow rate at the core nozzle exit\\
$V_{cnex}$ & Velocity at the core nozzle exit\\
\end{longtable*}}

\section{Introduction}
\lettrine{U}{ltra}-high-bypass-ratio (UHBR) turbofan engines are a potential enabling technology for achieving next-generation fuel/energy consumption reduction targets. Accordingly, various aircraft concepts have been proposed that account for this expected technological advancement. One such configuration is the Transonic Truss-Braced Wing (TTBW), developed by Boeing through the Subsonic Ultra Green Aircraft Research (SUGAR) program. Among the numerous integration benefits of its high-wing design is allowing ample clearance for large-diameter, UHBR engines. In turn, these engines raise questions of propulsion/airframe integration that can only be answered through computational fluid dynamics analysis.

Several researchers have studied the flow over engines. Most of the previous studies~\cite{Berry1994,SibilliSavill2011,HookerEtAl2013,MalouinEtAl2015,SavelyevEtAl2016,StankowskiEtAl2017,Berguin2018} were aimed at performing a thrust-drag bookkeeping to carry out the PAI studies. Commercial software such as ANSYS FLUENT and STAR-CCM+ have been employed by some researchers~\cite{SibilliSavill2011,MalouinEtAl2015,StankowskiEtAl2017,Berguin2018} to model the aerodynamics of the engine. In some cases~\cite{Palmer2019,PalumboEtAl2022,HookerEtAl2013}, NASA's OVERFLOW~\cite{NicholsBuning2017} and USM3D solvers~\cite{FrinkEtAl1998} have been utilized to perform the engine/wing/aircraft level CFD simulations. Further, some researchers~\cite{GuEtAl2018,CarrierEtAl2022} have utilized SU2~\cite{EconomonEtAl2016} which is an open-source code to predict the flow around the aircraft. However, the engine was not modeled in their CFD analyses. Less commonly, a custom solver based on Reynolds Averaged Navier-Stokes (RANS) equations~\cite{SavelyevEtAl2016} has been used to carry out the CFD studies. Some of the previous CFD studies used a structured grid~\cite{MalouinEtAl2015,SavelyevEtAl2016,StankowskiEtAl2017,Berguin2018,Palmer2019,PalumboEtAl2022} while the other studies utilized either an unstructured~\cite{SibilliSavill2011,HookerEtAl2013,CarrierEtAl2022} or a hybrid grid~\cite{GuEtAl2018}.\\
\indent{The goal of the current work was to develop and share a publicly-accessible CFD model of the flow over an ultra high bypass ratio turbofan engine. SU2 along with a hybrid grid was utilized to develop the CFD model. The model was validated against a previous OVERFLOW-based CFD study~\cite{Palmer2019,PalumboEtAl2022}. In the following sections, first described is the engine geometry utilized for creating the grid. Following this, the hybrid grid is described along with boundary conditions and details of the solver and settings used in SU2. Results for three flow-over-the-engine and thrust-drag bookkeeping studies are also described and discussed. Finally, a summary of the results is presented along with short notes on potential future work.}

\section{Engine Geometry}
\begin{figure}[H]
\centering
\begin{subfigure}{.5\textwidth}
  \centering
  \includegraphics[width=1\linewidth]{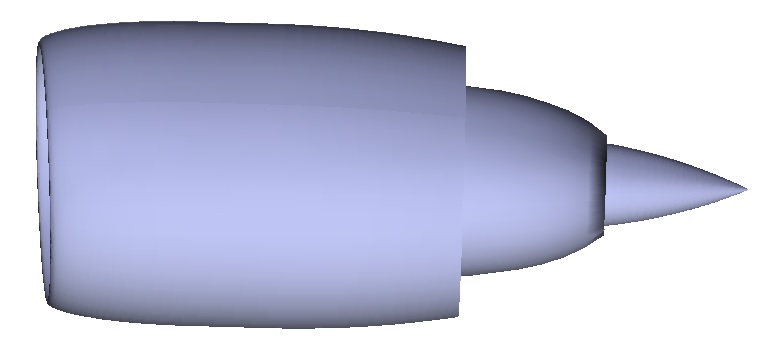}
  \caption{Front View}
  \label{fig_engine_geometry_a}
\end{subfigure}%
\begin{subfigure}{.5\textwidth}
  \centering
  \includegraphics[width=0.8\linewidth]{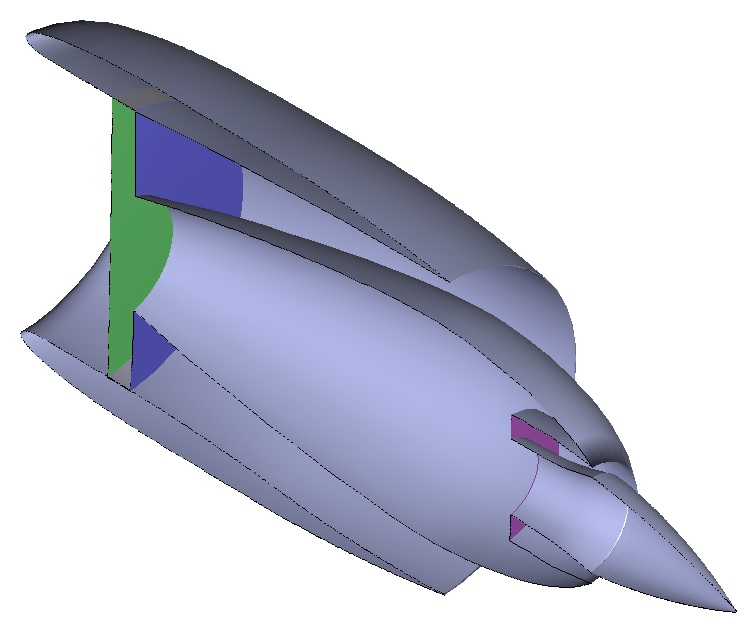}
  \caption{Isometric view of the cross-section}
  \label{fig_engine_geometry_b}
\end{subfigure}
\caption{Geometry of the rescaled NASA N+3 engine.}
\label{fig_engine_geometry}
\end{figure}

The engine geometry utilized in the current flow studies is a combination of a rescaled NASA N+3 engine core and an outer cowling geometry provided by Boeing. An elaborate procedure~\cite{Palmer2019,PalumboEtAl2022} was used to create this geometry from a reference NASA N+3 engine~\cite{JonesEtAl2017}. In their work, Jones \textit{et al.}~\cite{JonesEtAl2017} provided a drawing for the reference NASA N+3 engine. That drawing was scaled to the NASA reference fan diameter of 100 inches. Core radii at the fan nozzle station were determined by utilizing the given area for the reference NASA N+3 engine. The engine for the Boeing Transonic Truss-Braced Wing (TTBW) aircraft is supposed to have a fan diameter of 67 in. Therefore, the core radii obtained for reference NASA N+3 engine were then scaled using the fan diameter ratio. This core was then integrated with the outer cowling geometry received from Boeing to derive a modified NASA N+3 engine. The resulting geometry is shown in Fig.~\ref{fig_engine_geometry}. The fan entrance, the fan bypass nozzle entrance, and the core nozzle inlet are all color-coded and shown in the Fig.~\ref{fig_engine_geometry_b} through green, blue, and purple colors, respectively. SOLIDWORKS\textsuperscript{TM} was utilized to create the geometry and the corresponding CAD file can be found at \href{https://doi.org/10.6084/m9.figshare.25940911}{https://doi.org/10.6084/m9.figshare.25940911}.

\section{Computational Approach}
\begin{figure}[H]
    \centering
    \includegraphics[width=0.64\linewidth]{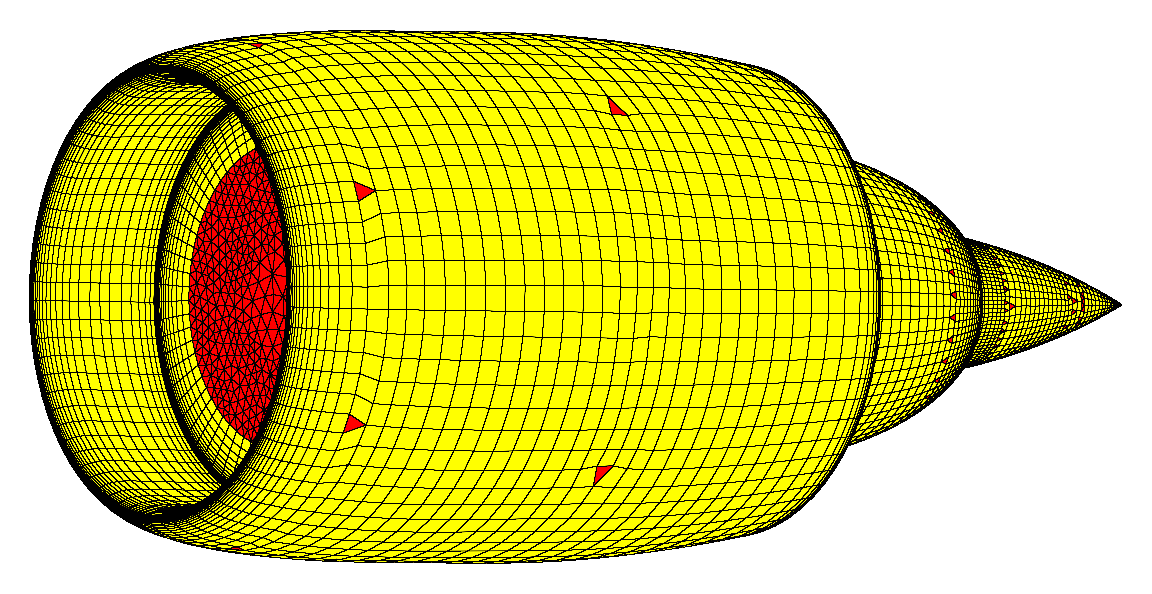}
    \caption{Surface grid for the rescaled N+3 engine model with quadrilateral (yellow) and triangular (red) cells.}
    \label{fig_surface_grid}
\end{figure}

\begin{figure}[H]
    \centering
    \includegraphics[width=0.8\linewidth]{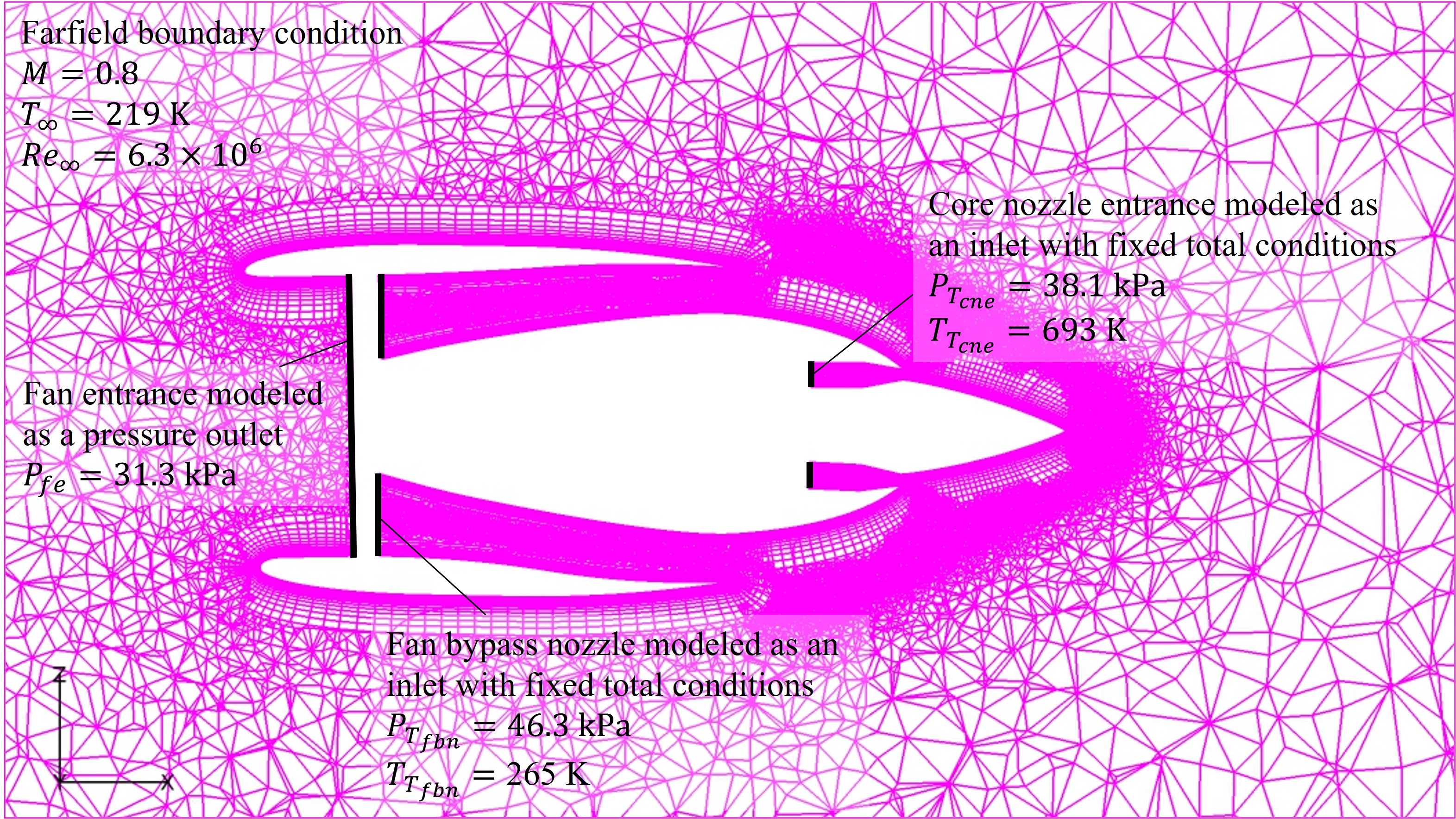}
    \caption{Grid and boundary conditions for the rescaled N+3, standard day, cruise condition.}
    \label{fig_BCs_and_mesh}
\end{figure}

A hybrid grid was generated for the rescaled N+3 engine geometry by utilizing the Cadence\textcircled{R} Fidelity Pointwise software. The grid inside and adjacent to the engine is structured. An unstructured grid is used to represent the farfield. The surface grid as shown in Fig.~\ref{fig_surface_grid} contained $48,326$ cells including $39,992$ quadrilateral cells and $8,334$ triangular cells. A cut-section view of the overall (volume) grid is shown in Fig.~\ref{fig_BCs_and_mesh}. A total of $5$ x $10^6$ cells including tetrahedral cells, pyramids, prisms and hexahedral cells were utilized to form the grid. The height of the first hexahedral cell adjacent to the wall boundaries was $2.54$ x $10^{-6}$ m. The mesh (grid) file can be found at \href{https://doi.org/10.6084/m9.figshare.25940911}{https://doi.org/10.6084/m9.figshare.25940911}.\\
\indent{The CFD studies were performed by using SU2~\cite{EconomonEtAl2016}. The Reynolds Averaged Navier-Stokes (RANS) equations along with the Spalart-Allmaras (S-A) model~\cite{SpalartAllamaras1992} were solved. The Jameson-Schmidt-Turkel (JST) convective scheme was utilized. An implicit Euler scheme was used to perform the time integration.}\\
\begin{table}[H]
\centering
\begin{tabular}{p{0.8in} p{0.8in} p{0.8in} p{0.8in} p{0.8in} p{0.8in}}
 \hline
 \textbf{Parameter} & \textbf{N+3} & \textbf{Rescaled N+3} & $\boldsymbol{M = 0.745}$ \textbf{variant} & \textbf{N+3 Sea-Level Static} & \textbf{Rescaled N+3 Sea-Level Static}\\ 
 \hline
 Altitude (ft) & $\num[group-separator={,}]{35000}$ & $\num[group-separator={,}]{35000}$ & $\num[group-separator={,}]{35000}$ & $0$ & $0$\\
 $M$ & $0.8$ & $0.8$ & $0.745$ & $0$ & $0.001$\\
 $T_{\infty}$ (K) & $219$ & $219$ & $219$ & $303$ & $303$\\
 $Re_{\infty}$ (${\textrm{m}}^{-1}$) & $6.3$ x $10^6$ & $6.3$ x $10^6$ & $5.9$ x $10^6$ & $0$ & $2.2$ x $10^4$\\
 $A_{fe}$ (${\textrm{m}}^2$) & $4.6$ & $2.1$ & $2.1$ & $2.1$ & $2.1$\\
 $\dot{m}_{fe}$ ($\textrm{kg}/\textrm{s}$) & $361$ & $162$ & $162$ & $782$ & $351$\\
 $P_{fe}$ (kPa) & $28.4$ & $31.3$ & $28.9$ & $85.9$ & $73.1$\\
 $\dot{m}_{fbn}$ ($\textrm{kg}/\textrm{s}$) & $347$ & $156$ & $156$ & $755$ & $339$\\
 $P_{T_{fbn}}$ (kPa) & $46.3$ & $46.3$ & $46.3$ & $118.4$ & $127.7$\\
 $T_{T_{fbn}}$ (K) & $265$ & $265$ & $265$ & $318$ & $318$\\
 $P_{T_{cne}}$ (kPa) & $38.1$ & $38.1$ & $38.1$ & $115.4$ & $115.4$\\
 $T_{T_{cne}}$ (K) & $693$ & $693$ & $693$ & $802$ & $802$\\
 \hline
\end{tabular}
\caption{Parameters for the cycle conditions simulated in the current study.}
\label{Table1}
\end{table}
\indent{Three cycle conditions were simulated numerically. These include two standard day, cruise conditions and a sea-level static condition. The first condition was a rescaled N+3 engine cycle with a Mach number of $0.8$. The second condition was a Mach $0.745$ variant of the rescaled N+3 engine cycle. The Mach number of $0.745$ was chosen because it is the cruise Mach number for one of the variants of the Boeing SUGAR TTBW aircraft. The third condition was a rescaled N+3 engine cycle for the sea-level static, hot day condition. A detailed list of parameters for N+3, rescaled N+3, the Mach $0.745$, and rescaled N+3 sea-level static conditions can be found in Table~\ref{Table1}. The flow area of the fan entrance for rescaled N+3, $M=0.745$ variant and rescaled N+3 sea-level static cases are scaled based on the fan diameter ratio. Specifically, for these three cases, $A_{fe}=(4.6)*(67/100)^2=2.1$ $\textrm{m}^2$}. The mass flow at the fan entrance for rescaled N+3, $M=0.745$ variant, and rescaled N+3 sea-level static cases are the anticipated values based on the isentropic flow equations. The procedures followed to derive the other parameters for rescaled N+3, $M=0.745$ variant, and rescaled N+3 sea-level static cases are described in the following paragraphs.\\
\indent{For} the rescaled N+3 case, except for the static pressure at the fan entrance all the parameters were kept the same as those in the N+3 engine cycle data for the standard day, cruise condition at $M=0.8$ which was provided in the work by Jones \textit{et al.}~\cite{JonesEtAl2017}. The static pressure at the fan entrance, $P_{fe}$ was obtained by trial and error. The value of $P_{fe}$ for the N+3 engine cycle for a standard day, cruise condition is 28.4 kPa. This value of $P_{fe}$ was chosen as an initial guess and was later tweaked to match the simulation result for the mass flow rate at the fan entrance with a scaled value of the N+3 mass flow rate. Specifically, the mass flow rate at the fan entrance for the N+3 cycle is $361$ kg/s. Scaling this mass flow rate based on the fan diameter ratio of $(67/100)$ results in $(361)*(67/100)^2=162$ kg/s. A $P_{fe}$ of $31.3$ kPa was found to match the mass flow rate at the fan entrance reasonably with the rescaled N+3 value and therefore, $P_{fe}$ was set to $31.3$ kPa. An illustrative summary of the boundary conditions for the rescaled N+3 cycle can be found in Fig.~\ref{fig_BCs_and_mesh}. An indirect method is used to model the fan. The fan entrance was modeled as a pressure outlet, and the fan bypass nozzle was modeled as an inlet with fixed total conditions. The core nozzle entrance was also modeled as an inlet with fixed total conditions. A farfield boundary condition has been used to specify the ambient conditions.\\
\indent{The $M=0.745$ variant condition is the second condition for which the parameters are listed in Table~\ref{Table1}. A separate N+3 engine cycle data was not available for $M=0.745$. Therefore, for the $M=0.745$ case, static and total pressures, and total temperatures at the fan bypass nozzle and core nozzle entrance were kept the same as those for the rescaled N+3 case. The pressure at the fan entrance was determined through trial and error as such to match the mass flow rate at the fan entrance with that for the rescaled N+3 case.}\\
\indent{The rescaled N+3 sea-level static condition was also simulated mainly to accomplish thrust-drag bookkeeping. The cycle condition for N+3 and rescaled N+3 cases for the sea-level static condition are shown in Table~\ref{Table1}. $M=0$ could not be simulated due to numerical stability issues. Instead, $M=0.001$ was simulated to represent the sea-level static condition for the rescaled N+3 engine. The static pressure at the fan entrance was set to an initial guess of $85.9$ kPa (static pressure at the fan entrance for the N+3 engine for the sea-level condition). Later this pressure was adjusted to achieve the mass flow rate of $351$ kg/s. Similar to the approach that was followed for deriving the mass flow rate for the rescaled N+3 condition, the mass flow rate of $351$ kg/s at the fan entrance was obtained by scaling the mass flow rate for the N+3 sea-level static condition by using the fan diameter ratio. The total pressure at the entrance of the fan bypass nozzle was set to an initial guess of $118.4$ kPa. The N+3 engine utilizes a variable area fan nozzle. However, the computational model described here assumes a fixed area for the fan nozzle. Therefore, the total pressure at the entrance of the fan bypass nozzle was adjusted to achieve the scaled (bypass) mass flow rate of $339$ kg/s. The total pressure and the total temperature at the entrance of the core nozzle were kept the same as the corresponding values for the N+3 sea-level static condition.}
\begin{figure}[H]
    \centering
    \includegraphics[width=0.64\linewidth]{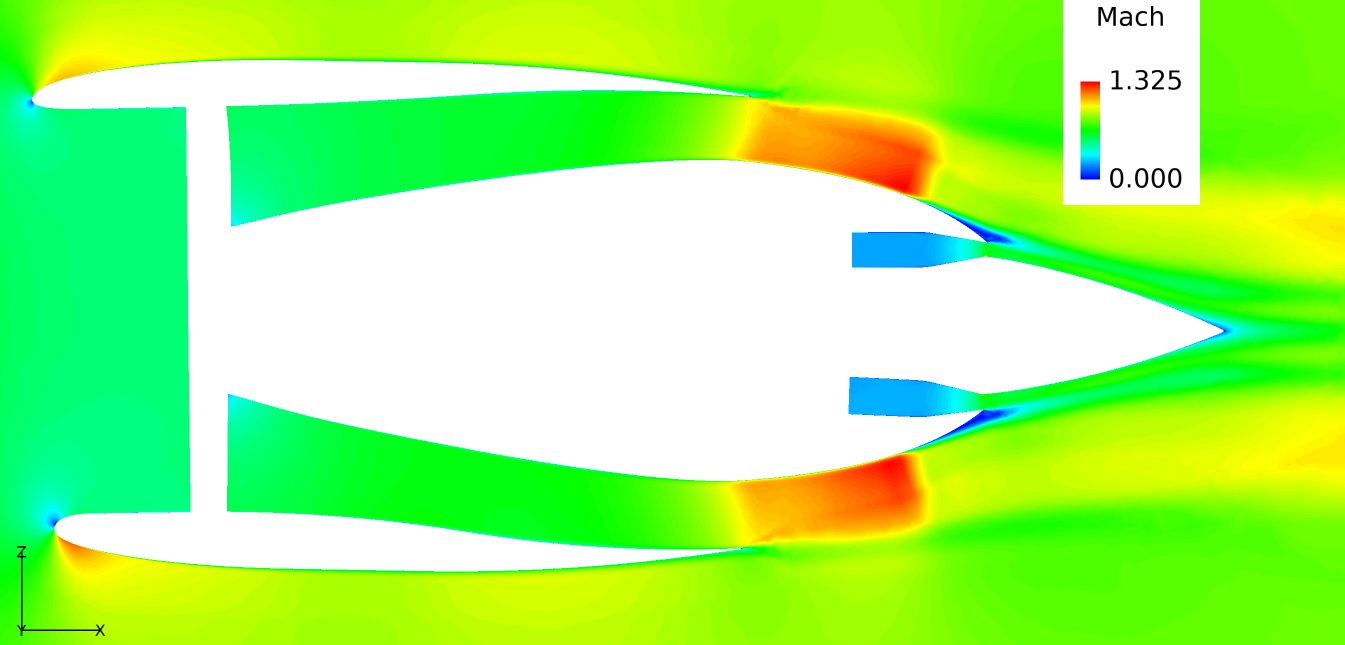}
    \caption{SU2-based Mach number plot for the rescaled N+3, cruise condition.}
    \label{fig_rescaled_N+3_M_plot}
\end{figure}
\begin{figure}[H]
    \centering
    \includegraphics[width=0.64\linewidth]{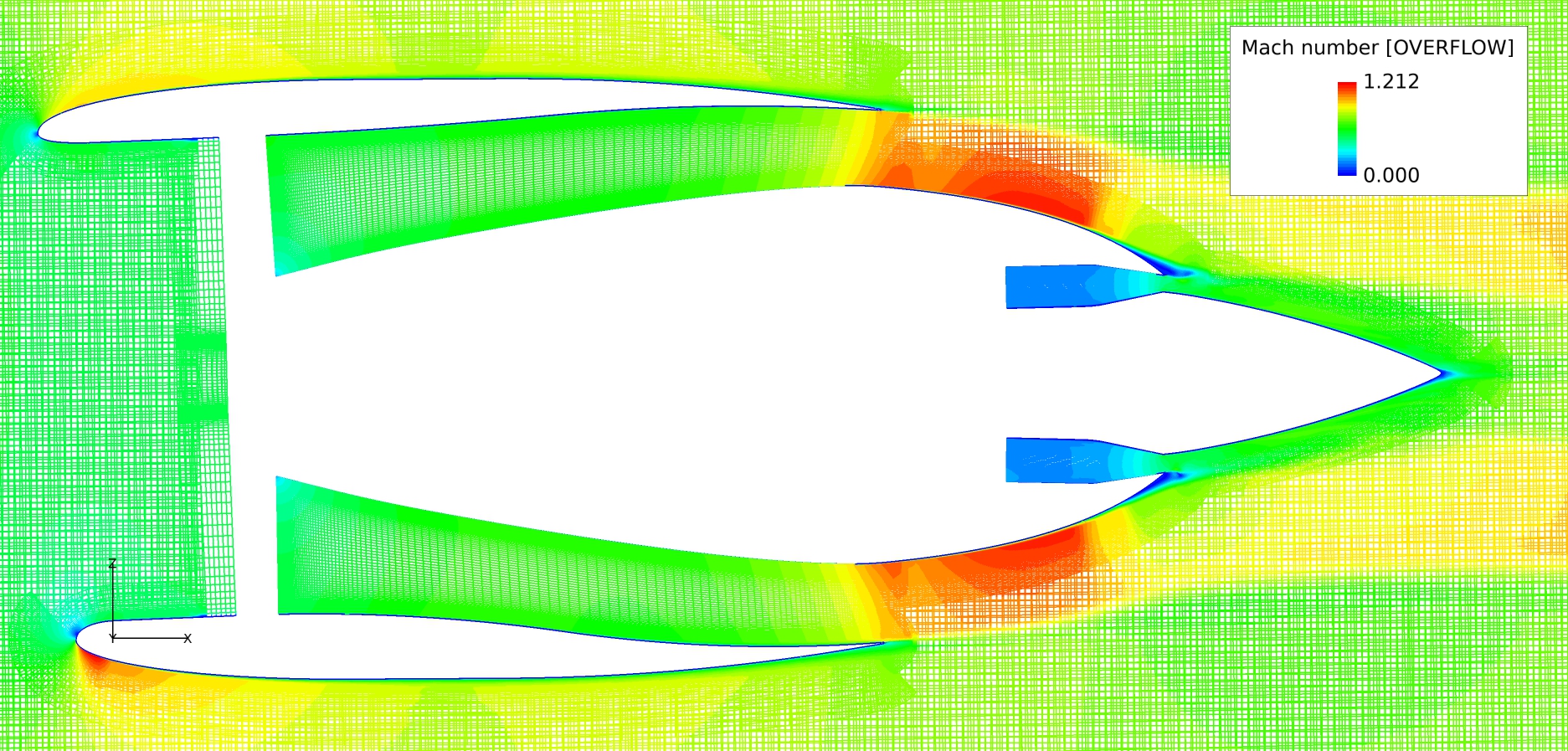}
    \caption{OVERFLOW-based Mach number plot for the rescaled N+3, cruise condition from previous work by Palmer~\cite{Palmer2019}.}
    \label{fig_OVERFLOW_rescaled_N+3_M_plot}
\end{figure}
\section{Results and Discussion}
The SU2-based engine model was utilized to simulate the rescaled N+3 and the $M=0.745$ variant, standard day, cruise conditions, and the rescaled N+3 sea-level static condition. The SU2 files (including result files) can be found at\\ \href{https://doi.org/10.6084/m9.figshare.25940911}{https://doi.org/10.6084/m9.figshare.25940911}.
\subsection{Results for the rescaled N+3, cruise condition and validation}
Fig.~\ref{fig_rescaled_N+3_M_plot} shows the Mach number plot for the rescaled N+3, standard day, cruise condition. Most of the flow goes through the fan nozzle which is consistent with the high-bypass design of the N+3 engine~\cite{JonesEtAl2017}. The flow is choked at the fan nozzle exit which is again consistent with that determined by Jones \textit{et al.}~\cite{JonesEtAl2017}.\\
\indent{The results for the rescaled N+3, cruise condition were validated against previous results by Palmer~\cite{Palmer2019}.
Fig.~\ref{fig_OVERFLOW_rescaled_N+3_M_plot} shows the previous Mach number plot for the rescaled N+3, cruise condition that was generated using OVERFLOW~\cite{NicholsBuning2017} along with a structured grid. The results from the SU2-based engine model matched fairly well with the previous OVERFLOW-based result. The peak Mach number that occurs at the fan nozzle exit in the current work was slightly different from that reported by Palmer~\cite{Palmer2019} due to the use of a finer grid in the studies performed by Palmer.}
\subsection{Results for the \textbf{\textit{M} = 0.745} variant}
\begin{figure}[H]
    \centering
    \includegraphics[width=0.64\linewidth]{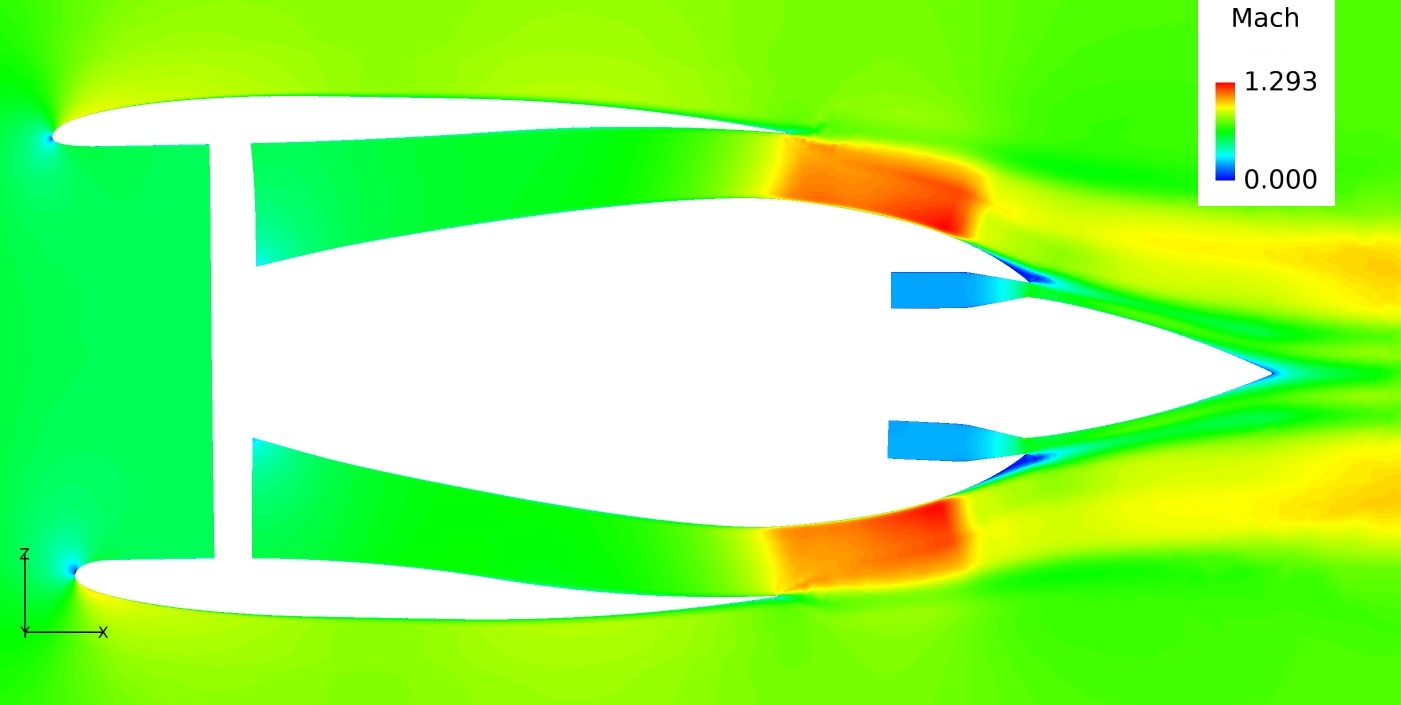}
    \caption{SU2-based Mach number plot for the $\boldsymbol{M=0.745}$ variant.}
    \label{fig_M_0.745_variant_M_plot}
\end{figure}

Fig.~\ref{fig_M_0.745_variant_M_plot} shows the Mach number plot for the $M=0.745$ variant. As expected, the Mach numbers for the $M=0.745$ variant were slightly lower than the Mach numbers for the rescaled N+3 case where the flight Mach number was $M=0.8$.
\subsection{Results for the rescaled N+3 sea-level static condition}
\begin{figure}[H]
    \centering
    \includegraphics[width=0.64\linewidth]{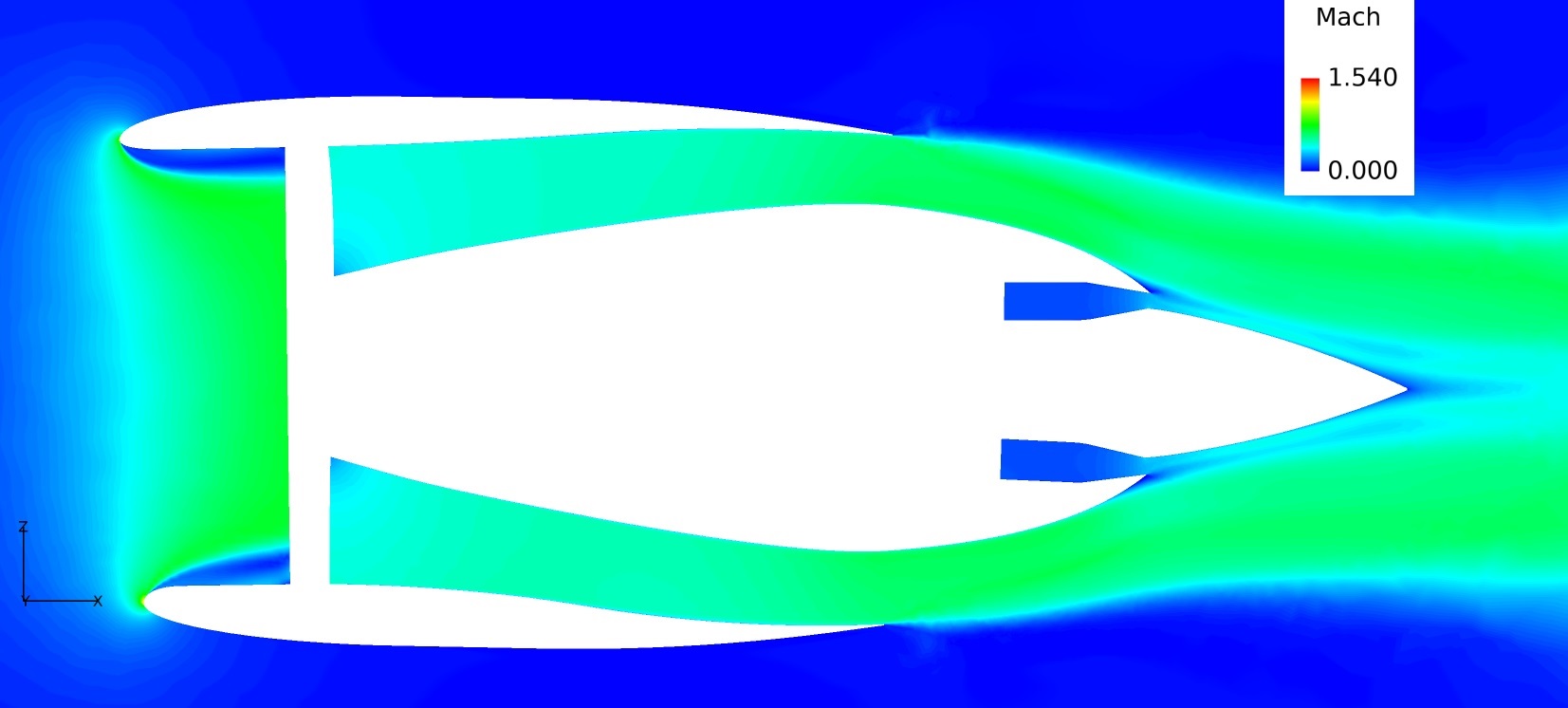}
    \caption{SU2-based Mach number plot for the rescaled N+3 sea-level static condition.}
    \label{fig_rescaled_N+3_sea_level_static_M_plot}
\end{figure}

Fig.~\ref{fig_rescaled_N+3_sea_level_static_M_plot} shows the Mach number plot for the rescaled N+3 sea-level static condition. Flow separation was observed at the inlet due to a fixed area fan nozzle that was used in the current computational model. It should be noted that the original N+3 engine~\cite{JonesEtAl2017} utilizes a variable area fan nozzle and the current CFD model assumes a fixed area fan nozzle. However, as also shown in Table~\ref{Table1}, the flow rate in the fan nozzle and the flow rate in the core nozzle for the rescaled N+3 engine were equal to their respective values for the reference N+3 engine. Therefore, the bypass ratio (28.25) remains the same between the rescaled and the reference N+3 engines. To achieve more accurate results for this rescaled N+3 sea-level condition, the reader(s) can replace the current grid with a different grid that would incorporate a larger area at the exit of the fan bypass nozzle.
\begin{table}[H]
\centering
\begin{tabular}{p{2.8in} p{0.85in} p{0.85in} p{0.85in}}
\hline
Contributing force in N & Rescaled N+3 $M=0.8$ & $M=0.745$ & Rescaled N+3 sea-level static\\
\hline
${(\dot{m}V)}_{fbnex}$ &  $47331$ & $47473$ & $69680$\\
${(\dot{m}V)}_{cnex}$ & $1980$ & $1876$ & $1521$\\
${(PA)}_{fbnex}$ & $-108$ & $-250$ & $-3417$\\
${(PA)}_{cnex}$ & $641$ & $709$ & $949$\\
Wall drag (viscous and pressure drag at the walls) & $9641$ & $10079$ & $9901$\\
Ram drag $({(\dot{m}V)}_0)$ & $38536$ & $35887$ & $0$\\
\hline
Net thrust (${(\dot{m}V)}_{fbnex}+{(\dot{m}V)}_{cnex}+{(PA)}_{fbnex}+{(PA)}_{cnex}+$wall drag$-$ram drag) & $20948$ & $24001$ & $78633$\\
\hline
Net thrust for reference N+3 engine & $24313$ & N/A & $127312$\\
\hline
Nacelle drag (difference between the net thrust for the sea-level static case and the rescaled N+3 cruise or $M=0.745$ case, respectively, minus ram drag) & $19148$ & $18745$ & N/A \\
\hline
\end{tabular}
\caption{Thrust-drag bookkeeping for the rescaled N+3 engine  cruise, the $\mathbf{M=0.745}$ variant, and the rescaled N+3 sea-level static conditions.}
\label{Table_thrust_drag}
\end{table}
\subsection{Thrust-drag bookkeeping}
Thrust-drag bookkeeping was performed to determine the engine thrust and nacelle drag for the rescaled N+3, cruise, and the $M=0.745$ variant cases. Table~\ref{Table_thrust_drag} shows the thrust and the nacelle drag for the rescaled N+3 cruise, the $M=0.745$ variant, and the rescaled N+3 sea-level static conditions. Thrust was calculated by accounting for the momentum and pressure at the exit of the fan bypass nozzle and the core nozzle, wall and ram drag. Note that gauge pressure was considered when accounting for the $PA$ terms. Thrust was found to be $\num[group-separator={,}]{20948}$ N (or $\num[group-separator={,}]{4709}$ lb) for the rescaled N+3 cruise condition and $\num[group-separator={,}]{24001}$ N (or $\num[group-separator={,}]{5396}$ lb) for the $M=0.745$ variant. For the rescaled N+3 cruise condition, the thrust was close to the thrust for the reference N+3 engine. For the rescaled N+3 sea-level static condition, the thrust predicted from the current computational model was $\num[group-separator={,}]{78633}$ N (or $\num[group-separator={,}]{17677}$ lb) which was lower than the thrust for the reference N+3 engine. The difference in the sea-level static thrust between the rescaled and reference N+3 engines could be because the reference N+3 engine uses a variable area fan nozzle and the current model assumes a fixed area fan nozzle. Subsequently, the nacelle drag for the rescaled N+3 cruise and the $M=0.745$ variant cases was calculated by calculating the difference between the net thrust for the sea-level static case and the rescaled N+3 cruise or $M=0.745$ case, respectively, and subtracting the ram drag from that difference. The nacelle drag was found to be $\num[group-separator={,}]{19148}$ N (or $\num[group-separator={,}]{4305}$ lb) for the rescaled N+3 cruise condition and $\num[group-separator={,}]{18745}$ N (or $\num[group-separator={,}]{4214}$ lb) for the $M=0.745$ variant.
\section{Conclusion}
The numerical results from an SU2-based CFD model of a high-bypass turbofan engine were presented in the current work for three conditions. The first two conditions were a rescaled N+3, standard day, cruise condition with $M=0.8$, and a $M=0.745$ variant of the rescaled N+3 case. The results for the rescaled N+3 condition were validated against the previous, OVERFLOW-based results~\cite{Palmer2019}. The results for the $M=0.745$ variant find relevance concerning the $M=0.745$ variant of the Boeing SUGAR TTBW aircraft. A third condition which is the rescaled N+3, sea-level static condition was also studied. Thrust-drag bookkeeping was also performed. The nacelle drag was found to be $\num[group-separator={,}]{19148}$ N (or $\num[group-separator={,}]{4305}$ lb) for the rescaled N+3 cruise condition and $\num[group-separator={,}]{18745}$ N (or $\num[group-separator={,}]{4214}$ lb) for the $M=0.745$ variant. The SU2 files including the mesh (grid) and the result files along with the CAD file for the rescaled N+3 engine are available at \href{https://doi.org/10.6084/m9.figshare.25940911}{https://doi.org/10.6084/m9.figshare.25940911}. The authors hope that the current SU2-based engine model will be useful for carrying out PAI and other studies relevant to the design and development of next-generation aircraft.
\section*{Funding Sources}
This work was supported by the National Aeronautics and Space Administration (NASA) University Leadership Initiative (ULI) “Advanced Aerodynamic Design Center for Ultra-Efficient Commercial Vehicles” (Award NNX17AJ95A).

\section*{Acknowledgments}
The authors acknowledge the Boeing Company for generating and sharing the CAD of the outer cowling that was used in the current studies. The authors also acknowledge the ISAAC cluster at the University of Tennessee, Knoxville where the SU2 simulations were carried out.

\bibliography{references}

@techreport{Berguin2018,
  title       = {CFD Study of an Over-Wing Nacelle Configuration},
  author      = {Berguin, Steven H. and Renganathan, Sudharshan Ashwin and Ahuja, Jai and Chen, Mengzhen and Perron, Christian and Tai, Jimmy and Mavris, Dimitri N.},
  institution = {Georgia Institute of Technology},
  address     = {Atlanta},
  number      = {},
  year        = {2018},
  month = {},
  URL = {https://repository.gatech.edu/entities/publication/aaafa67a-2e1b-4b7a-82d3-4d3f559bfe2d},
  eprint = {https://repository.gatech.edu/entities/publication/aaafa67a-2e1b-4b7a-82d3-4d3f559bfe2d},
}

@inbook{Berry1994,
author = {Berry, D. L.},
title = {The Boeing 777 Engine/Aircraft Integration Aerodynamic Design Process},
booktitle = {International Council of Aeronautical Sciences},
publisher = {International Council of Aeronautical Sciences},
year = {1994},
URL = {https://www.icas.org/ICAS_ARCHIVE/ICAS1994/ICAS-94-6.4.4.pdf},
eprint = {https://www.icas.org/ICAS_ARCHIVE/ICAS1994/ICAS-94-6.4.4.pdf},
}

@inbook{CarrierEtAl2022,
author = {Gerald G. Carrier and Guillaume Arnoult and Nicolo Fabbiane and Jean-Sebastien Schotte and Christophe David and Sébastien Defoort and Emmanuel Benard and Martin Delavenne},
title = {Multidisciplinary analysis and design of strut-braced wing concept for medium range aircraft},
booktitle = {AIAA SCITECH 2022 Forum},
publisher = {AIAA SCITECH 2022 Forum},
chapter = {},
pages = {},
year = {2022},
doi = {10.2514/6.2022-0726},
eprint = {https://arc.aiaa.org/doi/pdf/10.2514/6.2022-0726},
}

@article{EconomonEtAl2016,
author = {Economon, Thomas D. and Palacios, Francisco and Copeland, Sean R. and Lukaczyk, Trent W. and Alonso, Juan J.},
title = {SU2: An Open-Source Suite for Multiphysics Simulation and Design},
journal = {AIAA Journal},
volume = {54},
number = {3},
pages = {828-846},
year = {2016},
doi = {10.2514/1.J053813},
}

@article{FrinkEtAl1998,
author = {Frink, Neal T.},
title = {Tetrahedral Unstructured Navier-Stokes Method for Turbulent Flows},
journal = {AIAA Journal},
volume = {36},
number = {11},
pages = {1975-1982},
year = {1998},
doi = {10.2514/2.324},
eprint = {https://doi.org/10.2514/2.324},
}

@article{GuEtAl2018,
author = {Gu, Xiangyu and Ciampa, Pier Davide and Nagel, Björn},
title = {An automated CFD analysis workflow in overall aircraft design applications},
journal = {CEAS Aeronautical Journal},
volume = {9},
pages = {3-13},
year = {2018},
doi = {10.1007/s13272-017-0264-1},
}

@inbook{HookerEtAl2013,
author = {John R. Hooker and Andrew Wick and Cale H. Zeune and Anthony Agelastos},
title = {Over Wing Nacelle Installations for Improved Energy Efficiency},
booktitle = {31st AIAA Applied Aerodynamics Conference},
publisher = {31st AIAA Applied Aerodynamics Conference},
chapter = {},
pages = {},
year = {2013},
doi = {10.2514/6.2013-2920},
eprint = {https://arc.aiaa.org/doi/pdf/10.2514/6.2013-2920}
}

@techreport{JonesEtAl2017,
  title       = {An N+3 Technology Level Reference Propulsion System},
  author      = {Jones, M. S. and Haller, W. J. and Tong, M. T.},
  institution = {NASA, Glenn Research Center},
  address     = {Cleveland, Ohio},
  number      = {},
  year        = {2017},
  month = {},
  URL = {https://ntrs.nasa.gov/citations/20170005426},
}

@article{MalouinEtAl2015,
author = {Malouin, Benoit and Gari\'{e}py, Martin and Tr\'{e}panier, Jean-Yves and Laurendeau, \'{E}ric},
title = {Internal Drag Evaluation for a Through-Flow Nacelle Using a Far-Field Approach},
journal = {Journal of Aircraft},
volume = {52},
number = {6},
pages = {1847-1857},
year = {2015},
doi = {10.2514/1.C033093},
eprint = { https://doi.org/10.2514/1.C033093},
}

@manual{NicholsBuning2017,
author= {Nichols, R. H. and Buning, P. G.},
title = {User’s Manual for OVERFLOW 2.2},
organization = {University of Alabama at Birmingham},
  address      = {Birmingham},
  year         = {2018},
}

@mastersthesis{Palmer2019,
author = {David Palmer},
title = {Propulsion/airframe Integration Study of an Ultra High Bypass Ratio Turbofan and a Slotted, Natural-Laminar-Flow Wing},
school = {University of Tennessee, Knoxville},
year = {2019},
URL = {https://trace.tennessee.edu/utk_gradthes/5528/},
}

@inbook{PalumboEtAl2022,
author = {Oriana Palumbo and David E. Palmer and Tristan D. Wall and Shreyash Gulati and James G. Coder},
title = {Propulsion/Airframe Integration Study for Ultra High Bypass Ratio Turbofan and a Slotted, Natural-Laminar-Flow Wing},
booktitle = {AIAA SCITECH 2022 Forum},
publisher={AIAA Scitech 2022 Forum},
chapter = {},
pages = {},
year = {2022},
doi = {10.2514/6.2022-2481},
}

@article{SavelyevEtAl2016,
author = {Savelyev,Andrey  and Zlenko,Nikolay  and Matyash,Evgeniy  and Mikhaylov,Sergey  and Shenkin,Andrey },
title = {Optimal design and installation of ultra high bypass ratio turbofan nacelle},
journal = {AIP Conference Proceedings},
volume = {1770},
number = {1},
pages = {030123},
year = {2016},
doi = {10.1063/1.4964065},
eprint = {https://aip.scitation.org/doi/pdf/10.1063/1.4964065},
}

@inbook{SibilliSavill2011,
author = {Sibilli, Thierry and Savill, Mark},
title = "{Computational Fluid Dynamics Drag Prediction and Decomposition for Propulsive System Integration}",
volume = {1: Aircraft Engine; Ceramics; Coal, Biomass and Alternative Fuels; Wind Turbine Technology},
series = {ASME Turbo Expo: Power for Land, Sea, and Air},
publisher = {ASME Turbo Expo: Power for Land, Sea, and Air},
pages = {257-264},
year = {2011},
month = {06},
doi = {10.1115/GT2011-46214},
eprint = {https://asmedigitalcollection.asme.org/GT/proceedings-pdf/GT2011/54617/257/2756018/257\_1.pdf},
}

@article{StankowskiEtAl2017,
author = {Stankowski, Tomasz P. and MacManus, David G. and Robinson, Matthew and Sheaf, Christopher T.},
title = {Aerodynamic Effects of Propulsion Integration for High Bypass Ratio Engines},
journal = {Journal of Aircraft},
volume = {54},
number = {6},
pages = {2270-2284},
year = {2017},
doi = {10.2514/1.C034150},
eprint = {https://doi.org/10.2514/1.C034150},
}

@inbook{SpalartAllamaras1992,
author = {P. Spalart and S. Allmaras},
title = {A one-equation turbulence model for aerodynamic flows},
booktitle = {30th Aerospace Sciences Meeting and Exhibit},
chapter = {},
pages = {},
year = {1992},
doi = {10.2514/6.1992-439},
eprint = {https://arc.aiaa.org/doi/pdf/10.2514/6.1992-439}
}

\end{document}